\documentclass[twocolumn]{USG-preprint}
\usepackage[numbers,square,sort&compress]{NJDnatbib}
\makeatletter
\renewcommand{\bibfont}{\reset@font\fontfamily{\rmdefault}\fontsize{8.5}{11}\selectfont}
\makeatother
\usepackage{anyfontsize}
\usepackage{colortbl}
\usepackage{xcolor}
\usepackage{amsmath}
\usepackage{amssymb}
\usepackage[version=4]{mhchem}
\usepackage{threeparttable}
\usepackage{makecell}
\graphicspath{{./figs/}{./images/}}

\articletype{PREPRINT}
\journal{}

\begin{document}

\title{Charge-Based Collective Variables for Enhanced Sampling of Reactive Processes}

\author[1,2]{Simone Perego}
\author[1,3]{Jintu Zhang}
\author[3]{Tingjun Hou}
\author[1]{Michele Parrinello}
\author[1]{Luigi Bonati}

\authormark{PEREGO \textsc{et al.}}
\titlemark{Charge-Based Collective Variables for Enhanced Sampling of Reactive Processes}

\address[1]{\orgdiv{Atomistic Simulations, }\orgname{Italian Institute of Technology, }%
\orgaddress{\state{Genova 16152, }\country{Italy}}}
\address[2]{\orgdiv{Department of Innovative Technologies, }\orgname{University of Applied Sciences and Arts of Southern Switzerland, }%
\orgaddress{\state{6962 Lugano, }\country{Switzerland}}}
\address[3]{\orgdiv{College of Pharmaceutical Sciences, }\orgname{Zhejiang University, }%
\orgaddress{\state{Hangzhou 310058, Zhejiang, }\country{China}}}

\corres{Luigi Bonati (\email{luigi.bonati@iit.it}), Michele Parrinello (\email{michele.parrinello@iit.it})}


\abstract[Abstract]{The success of enhanced sampling depends critically on the choice of collective variables, which, for chemical and catalytic reactions, are commonly built on geometric descriptors that track bond breaking/formation and interactions with the active site. For heterogeneous catalysis, where reactivity is often governed by redistribution of the electron density between the surface and the adsorbates, changes in atomic partial charges can provide a physically motivated measure of reaction progress. Here, we introduce charge-based collective variables built from the predictions of a multitask MACE model, providing both the interatomic potential and the collective variable within a single differentiable framework. We test this approach on two catalytic systems. First, we investigate nitrogen dissociation on Fe(111), where the adsorbate charge drives reversible adsorption and dissociation while concentrating exploration near the reactive free-energy valley, thereby improving reweighting efficiency. We then examine ammonia decomposition on a bimetallic iron–cobalt surface, demonstrating that a charge-based collective variable can drive all three consecutive dehydrogenation steps across distinct local environments. These results demonstrate how learned electronic descriptors can guide the sampling of catalytic reactions without requiring prior specification of the active site.
}

\maketitle

\section{Introduction}\label{sec:intro}
Studying dynamical reactive processes, such as heterogeneous catalysis under \textit{operando} conditions, requires approaches that capture the evolving interactions between the reacting species and the environment~\cite{Schlogl2015,Grajciar2018,Zhang2020Acc,Piccini2022,van2024following,van2026first}.
Molecular dynamics offers a direct route to describing these processes at finite temperature~\cite{FrenkelSmit1996}, but the time scales of catalytic transformations are generally much longer than those accessible to standard simulations.
Enhanced sampling methods~\cite{Henin2022} such as umbrella sampling~\cite{Torrie1977} and metadynamics~\cite{Laio2002,Bussi2020}, together with more recent developments such as on-the-fly probability enhanced sampling (OPES)~\cite{Invernizzi2020}, address this limitation by introducing a bias potential that accelerates fluctuations along a small set of collective variables (CVs). The potential decreases the free energy barriers along the selected degrees of freedom and increases the probability to sample the rare but crucial configurations that connect the metastable states. If the biased variables resolve the slow modes of the process, these approaches make it possible both to observe repeated reactive events and to reconstruct the underlying free-energy landscape.

However, the identification of suitable CVs remains a central issue \cite{Piccini2022,Raucci2022}. They must not only distinguish the reactant and product states, but also promote motion through the transition-state region without forcing the system into unrelated, high-free-energy configurations. 
For reactions in the gas phase or in solution, CVs built from a small number of distances, coordination numbers, and angles often provide an effective description. However, in heterogeneous catalysis,  their construction is less straightforward.
The atoms that participate in the reaction may diffuse across the surface, the active environment may not be known beforehand, and different instances of the same nominal reaction can involve different active sites. 
These challenges become more pronounced under reaction conditions, where the catalyst can reconstruct and the active environments evolve over time~\cite{Schlogl2015}.

Machine-learning interatomic potentials (MLIPs)~\cite{Unke2021ChemRev} have substantially expanded the range of catalytic dynamics that can be simulated~\cite{Omranpour2025}. 
By reproducing electronic-structure energies and forces at a fraction of their original cost, they permit nanosecond-scale simulations of reactive interfaces containing thousands of atoms. 
Combined with enhanced sampling, they have exposed dynamical phenomena that are absent from static calculations, including the formation of dynamically activated environments and broad transition-state ensembles \cite{Zhou2022Restructuring,Yang2023,Bonati2023,Perego2024,Bocus2025Isobutene}. 
This greater configurational freedom, however, makes the CV problem even more severe. A geometric variable tailored to one adsorption site or one reaction step can become ineffective when the surface rearranges, the adsorbate changes its binding geometry, or the reaction follows a different channel. 
For example, in previous simulations of ammonia decomposition, converging the three consecutive dehydrogenation steps required different combinations of N--H coordination, adsorbate--surface coordination, and angular variables \cite{Perego2024}.

Many heterogeneous and electrocatalytic reactions are accompanied by changes in the electron density of the reacting species and their surroundings.
A prototypical example is \ce{N2} dissociation on iron, where electron donation from the metal into antibonding orbitals progressively weakens the \ce{N#N} triple bond \cite{Tsai1985,Mortensen1999}. 
Indeed, the charge of an adsorbate reports on its instantaneous electronic interaction with the entire environment. It can therefore retain its meaning as the adsorbate moves between sites or as the atoms forming the active environment change.

Our earlier work showed that this electronic information is especially useful in dynamical catalytic environments. 
For \ce{N2} on Fe(111), the charge transferred to the molecule distinguishes adsorption configurations according to their ability to weaken the N--N bond, revealing that geometrically distinct structures have similar catalytic power~\cite{Bonati2023}. 
The same descriptor also provided a unified picture across different surface terminations \cite{Tripathi2026} and even chemically different materials, such as barium hydride \cite{ToselloGardini2025}. For ammonia decomposition on iron surfaces, the evolution of the partial charges revealed a common electronic mechanism across multiple dehydrogenation steps and across geometrically distinct transition pathways \cite{Perego2024}. In both cases, however, charge was introduced only a posteriori, as an analysis tool.

Electronic quantities have long served as reaction coordinates in electron-transfer theory, where the vertical energy gap between diabatic states, or charge-localized states obtained from constrained density-functional theory, describes the collective reorganization of donor, acceptor, and environment \cite{Blumberger2006,Kaduk2012,Blumberger2015}. Atomic charges have also been biased in metadynamics simulations of proton-coupled electron transfer, with the required derivatives obtained by solving coupled-perturbed tight-binding equations~\cite{Gillet2018,Maag2023}. Machine-learning surrogates can provide a more direct solution: a neural-network model of the Wannier-center polarization has been biased to compute the free-energy surface of a ferroelectric \cite{Zhang2020,Xie2026}, and, very recently, atomic charges have been biased in QM/MM simulations of molecular reactions in solution and in enzymes \cite{Lei2026}.

Here, we build on these findings and leverage recent advances in machine-learning CVs \cite{Bonati2023mlcolvar,Zhu2026} to construct charge-based collective variables for heterogeneous catalytic processes.
We use graph neural networks (GNNs) to learn partial charges as continuous, differentiable functions of the atomic coordinates \cite{Zhang2024}, from which a scalar charge-based CV is constructed. 
In particular, we extend the MACE architecture used for interatomic potentials to also predict partial charges within a single multitask model, which allows the same features to be used for both energy and CV evaluation~\cite{Sun2022,Sipka2023}.

We first test this approach on \ce{N2} dissociation on Fe(111), showing that atomic charges can be learned alongside the interatomic potential without compromising accuracy. Compared to conventional geometric CVs, charge-based biasing concentrates sampling near the reactive free-energy valley, improves reweighting efficiency, and distinguishes different adsorption environments. We then apply this approach to \ce{NH3} dehydrogenation on FeCo(110), where a single charge-based CV enables all three consecutive dehydrogenation steps across distinct local environments. These examples demonstrate how learned atomic charges can be used to construct effective CVs for enhancing the sampling of catalytic reactions.

\begin{figure*}[t]
\centerline{\includegraphics[width=1\linewidth]{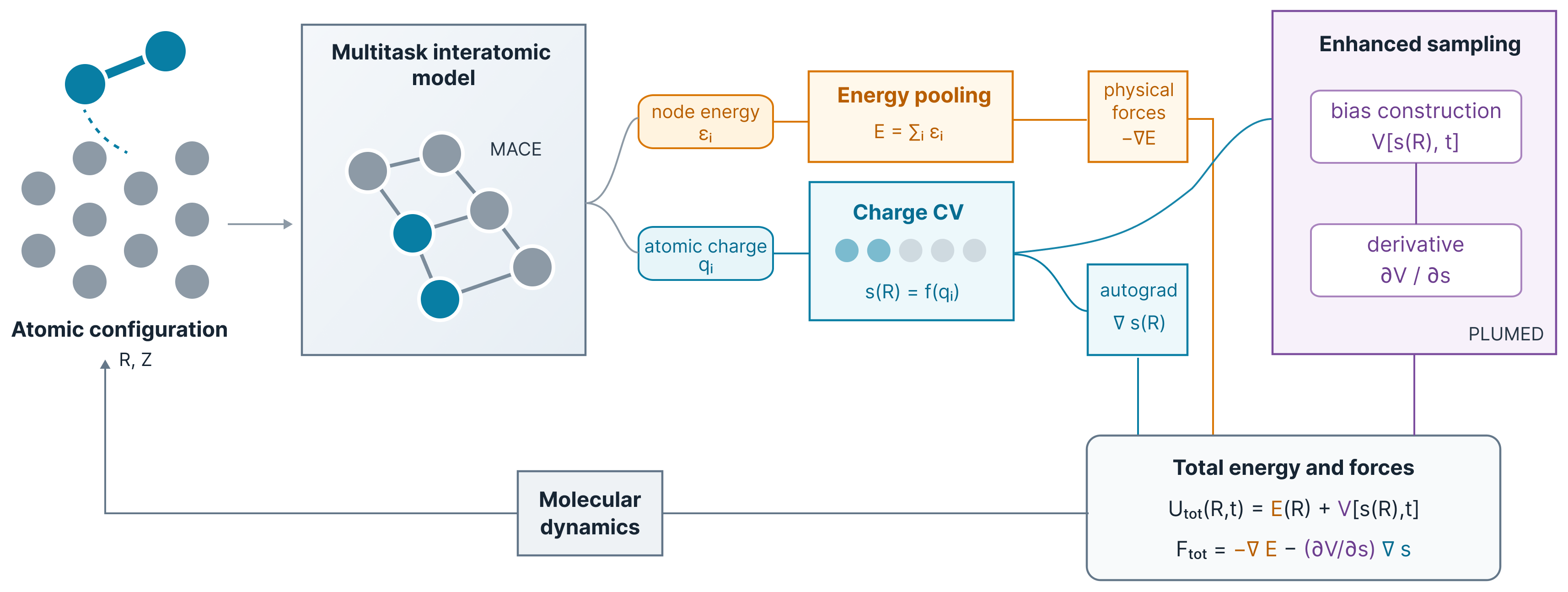}}
\caption{\textbf{Overview of the method.}
A multitask MACE GNN model maps the atomic configuration onto a shared equivariant representation and returns two atom-resolved quantities: atomic energy contributions and partial charges. 
Summation of the energy contributions gives the total potential energy, whereas pooling the predicted charges over the adsorbate defines the charge-based CV. 
Because this CV is a continuous function of the atomic coordinates, its derivatives are obtained by automatic differentiation. PLUMED uses the CV value to construct the enhanced-sampling bias and returns $\partial V/\partial s_q$; together with $\nabla_{\mathbf R}s_q$, which is calculated by the MD engine, they give the biasing force that is added to the physical one. 
Energy, forces, charge CV, and bias derivatives are therefore evaluated within one differentiable molecular-dynamics workflow.\label{fig:method}}
\end{figure*}

\section{Methods}\label{sec:methods}

The proposed approach, summarized in Figure~\ref{fig:method}, consists of three steps: learning atomic partial charges with a machine-learning model, constructing a scalar CV from the predicted charges, and using it to enhance sampling.
The following subsections describe each step, while computational details are reported in the SI.

\subsection{Learning atomic charges}\label{sec:charges}

The first step is to construct a differentiable model $f_{\theta}$ with parameters $\theta$ that maps an atomic structure $\mathbf R = \{\mathbf r_i\}_{i=1}^{N}$ and its chemical species $\mathbf Z = \{Z_i\}_{i=1}^{N}$ to a set of atomic partial charges,
\begin{equation}
    \{q_i\}_{i=1}^{N} = f_{\theta}(\mathbf R,\mathbf Z)
\end{equation}
The model can be implemented, for example, as an atom-centered feed-forward neural network or a graph neural network.
In the examples presented below, reference partial charges were obtained by Bader partitioning of the electronic densities from the density functional theory (DFT) datasets used to construct the machine-learning interatomic potentials \cite{Bader1990,Henkelman2006}.
For atom $i$, the reference charge was defined as
\begin{equation}
    q_i^{\mathrm{ref}} = n_i^{\mathrm{Bader}}-n_i^{\mathrm{val}}
\end{equation}
where $n_i^{\mathrm{Bader}}$ is the Bader-integrated electron population and $n_i^{\mathrm{val}}$ is the number of valence electrons represented by the pseudopotential (with this convention, positive values indicate electron accumulation).
The approach can also be used with other charge-partitioning schemes.

Given a dataset of reference charges, the parameters $\theta$ are optimized by minimizing the mean squared error over atoms and configurations,
\begin{equation}
\mathcal L_q = \frac{1}{N_{\mathrm{conf}}}
\sum_{c=1}^{N_{\mathrm{conf}}}\frac{1}{N_c}
\sum_{i=1}^{N_c}
\left( q_{ci}-q_{ci}^{\mathrm{ref}}\right)^2
\label{eq:charge-loss}
\end{equation}
where $N_{\mathrm{conf}}$ is the number of configurations, $N_c$ is the number of atoms in configuration $c$, and $q_{ci}$ and $q_{ci}^{\mathrm{ref}}$ are the predicted and reference charges, respectively.

While atomic charges can be learned with a dedicated ML model \cite{Bonati2023,Perego2024,Perego2025,Tripathi2026}, evaluating separate models for the energy and atomic charges introduces additional computational and memory costs. Here, we use a multitask model based on the MACE architecture \cite{Batatia2022,Batatia2025}, which predicts atomic energy contributions and partial charges from a shared equivariant representation, as illustrated in Figure~\ref{fig:method}. Schematically,
\begin{equation}
    (\mathbf R,\mathbf Z)
    \xrightarrow{\mathrm{message\ passing}}
    \{\mathbf h_i\}_{i=1}^{N}
    \xrightarrow{\mathrm{readout}}
    \{(\epsilon_i,q_i)\}_{i=1}^{N}
\end{equation}
where $\mathbf h_i$ denotes the node features of atom $i$, constructed through message passing over its local environment. Readout functions then map these features onto the scalar atomic energy contribution $\epsilon_i$ and partial charge $q_i$.
The total potential energy and physical forces are obtained as $
    E(\mathbf R)=\sum_i\epsilon_i(\mathbf R)$ 
and 
    $\mathbf F_i(\mathbf R)=-\frac{\partial E}{\partial\mathbf r_i}$.
The same model therefore provides both the physical potential and the atomic charges needed to construct the CV. A similar strategy, in which partial charges are predicted from a shared atomic representation, has been used to describe long-range electrostatics \cite{Unke2019,Unke2021}.

The model is trained against energies, forces, and atomic partial charges using the weighted objective:

\begin{align}
    \mathcal L &=
\lambda_E\,\mathcal L_E+
\lambda_F\,\mathcal L_F+
\lambda_q\,\mathcal L_q \\
\mathcal L_E &= \frac{1}{N_{\mathrm{conf}}}\sum_c
\left(\frac{ E_c-E_c^{\mathrm{ref}}}{N_c}\right)^2 \\
\mathcal L_F &= \frac{1}{3\sum_c N_c}\sum_{c,i,\alpha}
\left( F_{ci\alpha}-F_{ci\alpha}^{\mathrm{ref}}\right)^2
\end{align}
where the charge term is defined in Equation~\eqref{eq:charge-loss} and the relative loss weights $\lambda_E$, $\lambda_F$, and $\lambda_q$ balance the different units and numerical scales of the targets. The multitask formulation also supports datasets with incomplete labels: structures without reference charges still contribute to training through their energies and forces.

\subsection{Constructing a charge-based CV}\label{sec:cv}

The predicted atomic charges $\mathbf q(\mathbf R)=\{q_i(\mathbf R)\}_{i=1}^{N}$ can be combined into a differentiable scalar collective variable,
\begin{equation}
    s_q(\mathbf R)=s[\mathbf q(\mathbf R)]
\end{equation}
The function $s$ can take many forms, including the charge of a single atom or a smooth combination of several atomic charges.
For an adsorbate on a metallic surface, a natural choice is the sum of the charges on the adsorbate atoms,
\begin{equation}
    s_q^{\mathrm{sum}}(\mathbf R)=\sum_{i\in A}q_i(\mathbf R)
    \label{eq:cv}
\end{equation}
where $A$ denotes the selected adsorbate atoms. Variations in this coordinate can then be interpreted as the net charge transferred between the surface and the adsorbate.

Another way to build a scalar CV is to count how many atoms have charge within a given range:
\begin{equation}
    s_q^{\mathrm{count}}(\mathbf R)=\sum_{i\in A} \chi\big(q_i(\mathbf R)\big)
    \label{eq:cv-count}
\end{equation}
where $\chi$ is a continuous switching function that is 1 if the charge $q_i$ is in the target range and 0 otherwise (the specific form used in this work is reported in the SI). Rather than the total charge, this coordinate measures the number of atoms in a given electronic state.

Although both constructions include only the adsorbate atoms, their predicted charges depend on the surrounding environment through the message passing step of the GNN. The coordinate therefore responds to changes in both the adsorbate and the surface, without requiring the atoms forming the active site to be specified in advance.

\subsection{Enhanced sampling along the charge CV}

The charge-based CV is used to enhance sampling by adding a bias potential $V[s_q(\mathbf R),t]$ to the physical potential energy $E(\mathbf R)$:
\begin{equation}
    U_{\mathrm{tot}}(\mathbf R,t)
    = E(\mathbf R)+V[s_q(\mathbf R),t]
\end{equation}
The resulting bias force on atom $i$ follows from the chain rule:
\begin{equation}
    \mathbf F_i^{\mathrm{bias}}
    = -\frac{\partial V}{\partial s_q}\nabla_{\mathbf r_i} s_q
    \label{eq:bias}
\end{equation}
This expression separates two contributions: $\partial V/\partial s_q$ determines how the chosen enhanced-sampling scheme biases the charge coordinate, while $\nabla_{\mathbf r_i} s_q$ translates this bias into atomic forces according to the learned dependence on the atomic configuration. The latter is conveniently obtained by automatic differentiation through the multitask model. Because the coordinate depends on the surrounding configuration, its gradients must also be retained for atoms outside the selected group $A$. The resulting bias forces can promote rearrangements of both the adsorbate and the surface according to how they affect the predicted partial charges. Retaining these environmental derivatives is particularly important: omitting them could lead to unstable charge-biased simulations \cite{Gillet2018,Maag2023}.

The other factor in Equation~\eqref{eq:bias}, $\partial V/\partial s_q$, depends on the particular biasing protocol. Several CV-based methods, such as umbrella sampling\cite{Torrie1977} or metadynamics \cite{Laio2002,Bussi2020}, could be used to enhance the fluctuations of the learned charge-based CV. 
Here, we use on-the-fly probability enhanced sampling (OPES) \cite{Invernizzi2020,Invernizzi2022,Trizio2024}, which constructs an adaptive bias to drive the system towards a chosen target distribution $p^{\mathrm{tg}}(s)$. The bias associated with this target is, up to an additive constant,
\begin{equation}
    V(s)
    = \frac{1}{\beta}
      \log\frac{P(s)}{p^{\mathrm{tg}}(s)}
\end{equation}
where $P(s)$ is the unbiased equilibrium distribution and $\beta=(k_{\mathrm B}T)^{-1}$. Since $P(s)$  is not known a priori, OPES estimates it as sampling proceeds and updates the bias on the fly. Here, we choose the well-tempered target \cite{Barducci2008},
$p^{\mathrm{tg}}(s)\propto P(s)^{1/\gamma}$,
where the bias factor $\gamma>1$ controls the broadening of the equilibrium distribution.

The resulting trajectories also provide equilibrium information through reweighting. After discarding the initial transient and retaining the quasi-static bias regime, equilibrium averages are estimated as
\begin{equation}
    \langle O\rangle
    =
    \frac{\sum_{n=1}^{N}w_n O(\mathbf R_n)}
         {\sum_{n=1}^{N}w_n},
    \qquad
    w_n=e^{\beta V[s(\mathbf R_n),t_n]}
\end{equation}
where $N$ is the number of retained configurations. These weights yield probability distributions along either the charge coordinate or geometric descriptors $\mathbf z$, allowing free-energy profiles to be reconstructed as
$F(\mathbf z)=-k_{\mathrm B}T\log P(\mathbf z)$, up to a constant.  

To assess how effectively the sampled configurations contribute to equilibrium estimates, we can calculate the effective sample size (ESS):
\begin{equation}
N_{\mathrm{eff}}
= \frac{\left(\sum_{n=1}^{N}w_n\right)^2}
{\sum_{n=1}^{N}w_n^2}
\end{equation}
which expresses the size of the reweighted ensemble in terms of equally weighted samples, providing a measure of how efficiently the sampled configurations contribute after reweighting.

To implement the enhanced sampling workflow, we extended the interface between the MD engine LAMMPS \cite{Thompson2022} and the free energy plugin PLUMED \cite{Tribello2014,PLUMED2019} to evaluate the charge CV and its coordinate gradients directly within LAMMPS, alongside the interatomic potential. PLUMED then receives the CV value via the \verb|EXTRACV| functionality and returns the bias derivative $\partial V/\partial s_q$, which is combined with the coordinate gradients according to Equation~\eqref{eq:bias} to obtain the bias forces~\cite{tribello2025plumed}. This implementation keeps the charge CV independent of the biasing scheme, allowing it to be used with the range of enhanced-sampling methods available in PLUMED.

\begin{figure}[h!]
\centerline{\includegraphics[width=\linewidth]{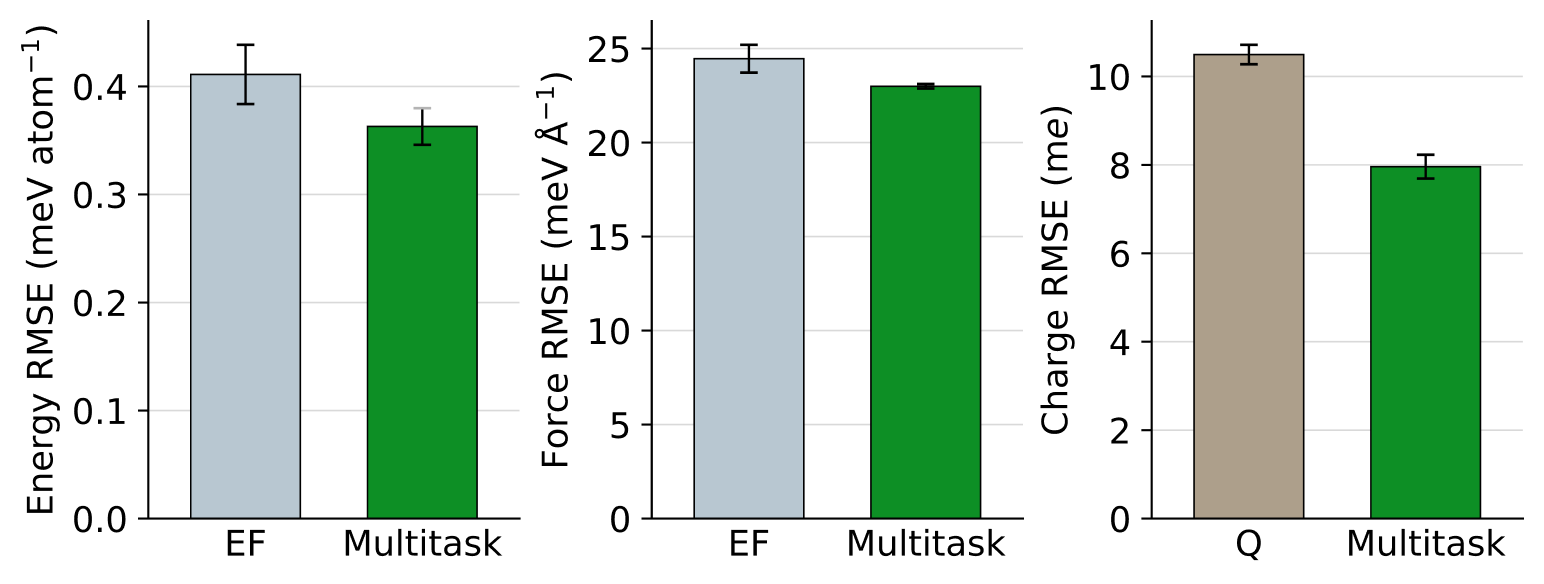}}
\caption{\textbf{Accuracy of the multitask model.} Root mean square errors for the multitask MACE model compared with two reference models, trained on energy+forces (EF) and charges only (Q). Bars indicate the mean and error bars the sample standard deviation over four independently trained models. Training curves for the different models are reported in the SI.\label{fig:accuracy}}
\end{figure}
\vspace{-1cm}
\section{Results and Discussion}\label{sec:results}
\begin{figure*}[t]
\centering
\includegraphics[width=\linewidth]{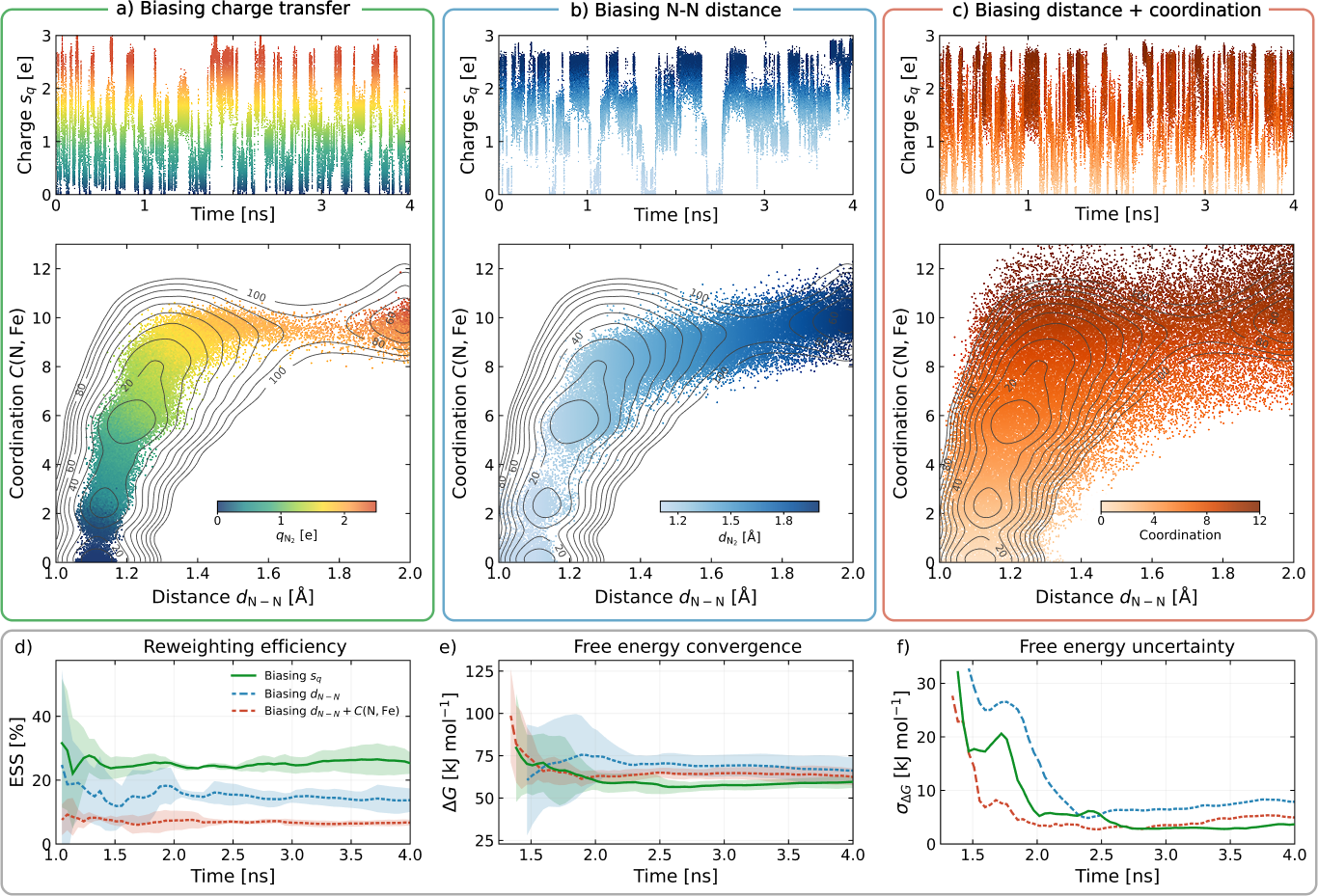}
\caption{\textbf{Comparison of charge-based and geometric biasing for \ce{N2} on Fe(111).}
Columns correspond to (a) biasing the charge coordinate $s_q$, (b) the N--N distance, and (c) the N--N distance together with N--Fe coordination.
The top row shows the time evolution of the charge CV for a replica of each protocol, and the middle row shows the sampled configurations, projected onto the N--N distance and N--Fe coordination.
Colors encode charge transfer in (a), N--N distance in (b), and N--Fe coordination in (c); the inset color scales apply to both rows.
Gray contours show the reweighted free-energy surface.
In the bottom panel, we report comparison across protocols: lines show the mean and shaded bands the standard deviation across replicas; we discard the first ns for equilibration.
(d) Cumulative relative effective sample size, $N_{\mathrm{eff}}/N$.
(e) Reweighted free-energy difference, $\Delta G_{B-A}$, between regions $A$ ($0\leq s_q\leq1.5\,e$) and $B$ ($2.0\leq s_q\leq2.7\,e$).
(f) Across-replica standard deviation of the free-energy differences in (e).
\label{fig:sampling}}
\end{figure*}

We first assess the approach for \ce{N2} dissociation on Fe(111) at 700~K \cite{Bonati2023}, examining in detail the accuracy of the multitask model, the sampling induced by the charge CV, and the reconstruction of the free-energy landscape. We then study \ce{NH3} dehydrogenation steps on a bimetallic surface, to test whether a single charge-based coordinate can promote successive reaction steps across different local catalytic environments.

\begin{figure*}[t!]
\centering
\includegraphics[width=0.87\linewidth]{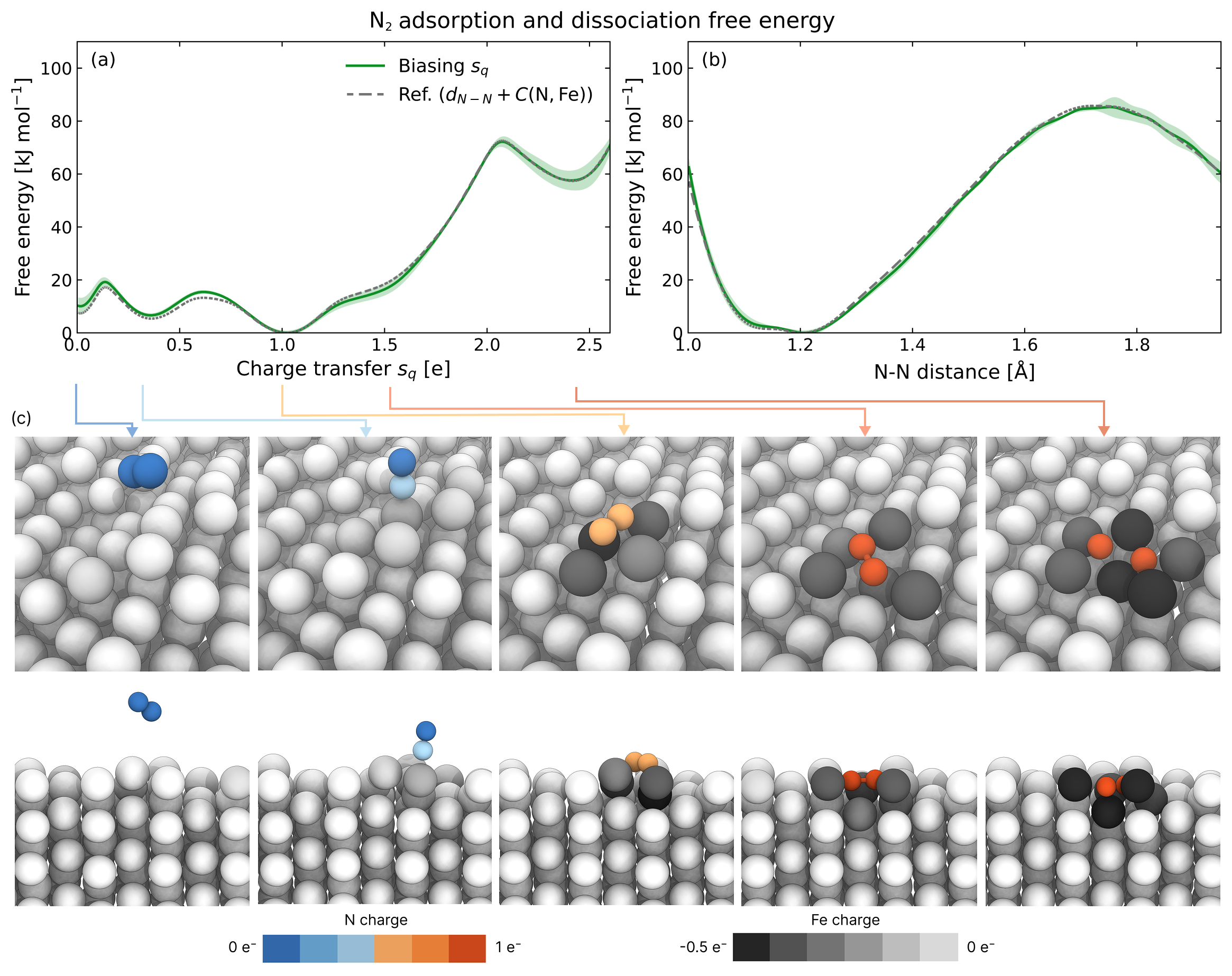}
\caption{\textbf{Free-energy profiles reconstructed from charge-based biasing.}
Reweighted free energies projected onto (a) the charge-transfer coordinate, $s_q$, and (b) the N--N distance.
Green curves correspond to biasing charge transfer; dashed gray curves correspond to the reference biasing the two geometrical CVs.
Curves and bands show mean and standard deviation across the replicas.
(c) Snapshots of representative configurations from each free-energy minimum, with atoms colored by their predicted charges using two distinct color scales.
\label{fig:n2-fes}}
\end{figure*}

\subsection{Accurate joint prediction of energies, forces, and charges}

We begin by evaluating to what extent atomic partial charges can be learned alongside energies and forces by training a multitask model and comparing its accuracy with models trained separately on energies and forces (EF) or partial charges (Q). We follow a two-stage training protocol that initially emphasizes force fitting, then increases the energy weight while reducing the learning rate. For the multitask model, the charge weight is also increased in the second stage. Full training details and learning curves are reported in the SI.

Figure~\ref{fig:accuracy} compares the test errors of the different models: with the same architecture and training schedule, the multitask model achieves slightly lower energy and force errors than the EF model. Charge predictions also improve, with the RMSE decreasing from approximately 10 to 8\,m$e$ compared with the Q model. These results indicate that joint training benefits both the potential and charge predictions, consistent with recent reports that auxiliary charge supervision can improve the accuracy and data efficiency of MLIPs~\cite{Neporozhnii2026,Deng2023}.

\subsection{Biasing charge transfer drives reversible \ce{N2} adsorption and dissociation}

We first test whether the learned charge-transfer coordinate can drive reactive sampling by performing OPES simulations of \ce{N2} on Fe(111), biasing the total charge of the molecule, $s_q=s_q^{\mathrm{sum}}$ (Equation~\eqref{eq:cv}, with $A$ the two N atoms), which corresponds to the net charge transferred from the surface to the adsorbate. We benchmark this electronic coordinate (Figure~\ref{fig:sampling}a) against two geometric descriptions: the N--N distance, which is the simplest descriptor of bond elongation (Figure~\ref{fig:sampling}b), and the optimized two-dimensional CV set comprising the N--N distance and N--Fe coordination used in Ref.~\cite{Bonati2023} (Figure~\ref{fig:sampling}c). Four independent replicas were performed for each protocol with the same biasing parameters.

To interpret the trajectories, we distinguish three broad regimes of $s_q$: gas-phase configurations have $s_q\approx0$, molecularly adsorbed configurations occupy intermediate values, and dissociated configurations typically have $s_q\gtrsim2\,e$. The charge-biased trajectory in the top row of Figure~\ref{fig:sampling}a exhibits repeated transitions among these regimes, demonstrating that biasing a single electronic coordinate can induce both adsorption and N--N bond cleavage. The geometric protocols (Figure~\ref{fig:sampling}b--c) also generate reactive events, although biasing the distance produces fewer complete adsorption and dissociation events than biasing either the charge-transfer CV or the two-dimensional geometric CV set.

The projections onto N--N distance and N--Fe coordination reveal how the choice of CV affects exploration (middle row of Figure~\ref{fig:sampling}a--c). Because the N--N distance only describes bond elongation, biasing this coordinate promotes dissociation once the molecule has reached a reactive adsorbed precursor, but provides limited control over transitions between molecular adsorption environments with similar bond lengths, since it drives the system in the direction orthogonal to the pathway connecting them (Figure~\ref{fig:sampling}b). Including N--Fe coordination allows the bias to distinguish these environments and broadens their exploration (Figure~\ref{fig:sampling}c). However, it also drives substantial excursions away from the low-free-energy valley. Charge-transfer biasing instead concentrates sampling more closely around the valley connecting molecular and dissociated configurations (Figure~\ref{fig:sampling}a). These differences are reflected in the reweighting efficiency (Figure~\ref{fig:sampling}d): the charge-biased simulations retain a larger effective fraction of sampled configurations than the geometrically biased simulations, particularly those biasing both the N--N distance and the coordination. 

Finally, we assessed the convergence of the thermodynamic estimates by calculating the free-energy difference between the low- and high-charge regions for the charge and the geometric CV protocols. While the estimates based on different biasing CVs reach similar values after approximately 2~ns and become stable (Figure~\ref{fig:sampling}e), the charge-biased simulations exhibit the smallest uncertainty thanks to their repeated recrossings and reaction-channel-focused sampling (Figure~\ref{fig:sampling}f).

\begin{figure*}[t]
\centerline{\includegraphics[width=0.98\linewidth]{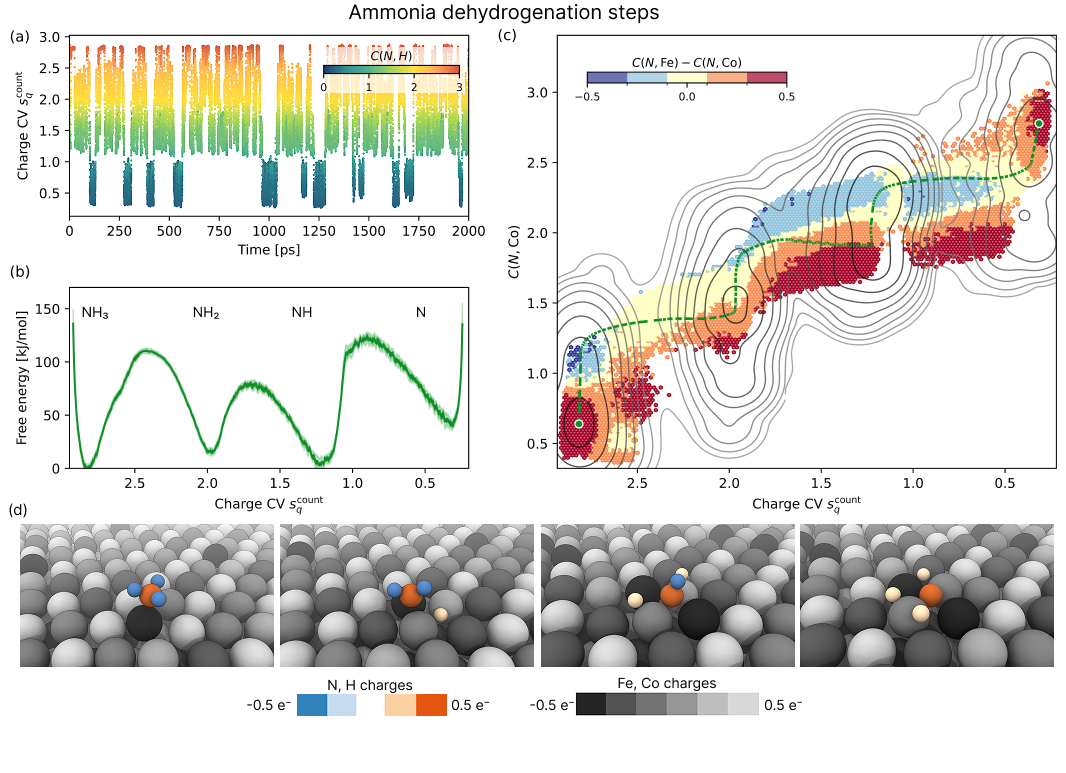}}
\caption{\textbf{Charge-driven sampling of ammonia dehydrogenation on FeCo(110).}
(a) Time evolution of the charge coordinate $s_q^{\mathrm{count}}$ over the first 2~ns of the 8~ns simulation, colored by the N--H coordination, showing repeated transitions among \ce{NH_x} intermediates.
(b) Reweighted free-energy profile along $s_q^{\mathrm{count}}$, spanning the three consecutive dehydrogenation steps.
(c) Sampled configurations projected onto $s_q^{\mathrm{count}}$ and N--Co coordination, $C(\mathrm{N,Co})$, colored by the local metal environment: Fe-rich (red), Co-rich (blue), and comparable Fe and Co coordination (yellow). Solid contours show the free-energy surface in this projection, while the dashed line indicates a schematic minimum-free-energy pathway.
(d) Representative configurations along the dehydrogenation pathway. Atomic colors indicate predicted partial charges, using two color scales as indicated in the legend.
\label{fig:nh3-results}}
\end{figure*}

We now examine the reweighted free-energy profiles along the charge-transfer coordinate and the N--N distance (Figure~\ref{fig:n2-fes}). The profiles obtained from charge-biased simulations closely agree with those reconstructed via reweighting from the reference simulation, supporting the ability of the learned electronic coordinate to enhance sampling and recover the underlying free-energy landscape.

The profiles also provide a chemical interpretation of the sampling behavior. Along $s_q$, several minima are resolved within the molecular region, whereas projection onto the N--N distance largely merges these environments into a single basin. Charge transfer thus distinguishes adsorption sites characterized by similar N--N bond lengths but different electronic interactions with the surface. This greater resolution reflects its sensitivity to the electronic changes accompanying adsorption and activation: electron donation from the surface can activate the N--N bond before substantial elongation occurs, and sufficient charge transfer to the adsorbate is required for bond cleavage~\cite{Bonati2023}. The learned electronic coordinate therefore provides a single biasing variable sensitive to both adsorption environments and N--N bond activation, combining focused exploration of the geometric free-energy valley with efficient reweighting and reproducible free-energy estimates.

\subsection{Sampling multiple ammonia dehydrogenation steps}

We next examine whether a charge-based CV can promote a sequence of chemical transformations by considering ammonia dehydrogenation on the bimetallic FeCo(110) surface~\cite{Perego2024DEAL}. Whereas \ce{N2} dissociation involves adsorption and cleavage of a single bond, ammonia undergoes three consecutive dehydrogenation steps,
\ce{NH_{$x$}^* -> NH_{$x-1$}^* + H^*}
($x=3,2,1$)~\cite{Lucentini2021}, which take place at different active sites~\cite{Perego2024}. The presence of inequivalent Fe, Co, and mixed adsorption environments further complicates a geometric description: a CV defined around a particular N--H bond or a selected set of surface atoms may not capture the relevant rearrangements across all three steps.

On the other hand, from the electronic point of view, each dehydrogenation step on the transition-metal surface is accompanied by a redistribution of charge on the reacting hydrogen atom, which changes from electron depletion when bonded to nitrogen to an excess of electrons once adsorbed on the metal~\cite{Perego2024}. To promote all dehydrogenation steps with a single charge-based CV, we therefore count the hydrogen atoms bonded to nitrogen by looking at their atomic charge, that is, by using $s_q=s_q^{\mathrm{count}}$ as in Equation~\eqref{eq:cv-count}, with $A$ being the three H atoms belonging to~\ce{NH3} (see SI). 

Biasing this coordinate promotes repeated transitions across all three dehydrogenation steps within the same simulation (Figure~\ref{fig:nh3-results}a), whereas our previous simulations of this reaction required step-specific combinations of geometric CVs~\cite{Perego2024,Perego2024DEAL}. Reweighting then produces a free-energy profile that covers the entire sequence from \ce{NH3} to \ce{N} (Figure~\ref{fig:nh3-results}b).
The snapshots in Figure~\ref{fig:nh3-results}d illustrate this common electronic signature: in each step, the hydrogen atom transferred to the surface changes from electron depletion to electron excess, so that $s_q^{\mathrm{count}}$ decreases by roughly one unit, despite the different adsorption geometries of the intermediates. The charge coordinate is therefore able to track the changes in hydrogen partial charges that accompany successive N--H bond cleavage events, without explicitly encoding the identity of the metal atoms at the active site. 

The local environments associated with the metastable states and reactive configurations can then be characterized \textit{a posteriori}. For this purpose, in Figure \ref{fig:nh3-results}c, we project the sampled configurations onto the charge CV and the N--Co coordination number, $C(\mathrm{N,Co})$, and we color the configurations by the difference between the N--Fe and N--Co coordination numbers, $C(\mathrm{N,Fe})-C(\mathrm{N,Co})$, to distinguish Fe-rich, Co-rich, and mixed environments.
As ammonia is progressively dehydrogenated, the coordination of nitrogen to the surface atoms increases, but the intermediates sample distinct local chemical environments. The \ce{NH3} free-energy minimum is associated predominantly with Fe-coordinated sites, whereas \ce{NH2} favors mixed environments with comparable Fe and Co coordination. \ce{NH} moves among Fe-rich, Co-rich, and mixed environments, while \ce{N} is again preferentially coordinated with Fe.
The transition regions between successive minima likewise reveal a step-dependent role of the local alloy composition. The first dehydrogenation proceeds through mixed Fe--Co environments, the second occurs across several types of sites, and the final step takes place predominantly in Fe-rich environments. Together, these results show that a single charge-based coordinate promotes successive dehydrogenation steps while allowing exploration of the chemically distinct surface environments involved, without specifying those environments in advance.

\section{Conclusions}\label{sec:conclusions}

Enhanced-sampling simulations of catalytic reactions typically rely on geometric collective variables that track the structural changes accompanying a reaction. In this paper, we have used machine learning to predict atomic charges and use them to build collective variables that directly enhance the sampling of the electronic process underlying activation. When chemical transformations are governed by a redistribution of the electronic density, biasing the partial charges can connect configurations through their electronic character, directing exploration towards reactive environments without specifying their geometry. 
This offers a route to constructing collective variables that retain their meaning across different adsorption environments, similar reaction steps, and potentially different systems that share the same electronic mechanism. This strategy concentrates sampling on chemically relevant configurations, improving the statistical efficiency of equilibrium estimates. 

From a methodological point of view, learned atomic charges can also be used to construct more elaborate collective variables beyond the simple combinations considered here. They could serve as inputs to dimensionality-reduction methods~\cite{Zhu2026}, including those designed to identify slow dynamical modes~\cite{PerezHernandez2013,bonati2021deep,zhuselftica}, or help guide path-sampling simulations~\cite{zhang2024combining}. Distributions of atomic charges could also be explored, drawing inspiration from the approach of Dietrich and Parrinello~\cite{Dietrich2026Principled}. Combining electronic and geometric descriptors could provide more complete reaction coordinates when charge redistribution is coupled to solvent reorganization or conformational changes. The framework could also be extended to other electronic observables, allowing the choice of descriptor to reflect the chemistry of the process under study. Finally, transfer learning techniques~\cite{falk2023transfer} could facilitate these extensions by reducing the number of reference data needed by adapting pretrained models to predict both the potential energy and electronic properties~\cite{novelli2025fast,bianchi2026electrified}.

Beyond heterogeneous catalysis, learned electronic descriptors could be useful for modeling chemical reactivity in complex environments. In electrocatalysis, changes in atomic partial charges help characterize the electronic changes that accompany interfacial reactions~\cite{Chan2015,Kristoffersen2021,Warburton2022}. In enzymatic catalysis, they characterize how interactions between substrates and catalytic residues evolve along reaction pathways~\cite{Berselli2026,Lei2026}. Together, these developments could establish learned electronic descriptors as an efficient and broadly transferable route to sampling chemical reactivity. 

\bmsubsection*{Supporting Information}
Supporting information contains: computational details regarding the ML models, the training datasets used, and the enhanced sampling simulations; additional results: learning curves for the ML models.

\bmsubsection*{Author Contributions}
\textbf{Simone Perego}: \textit{Methodology, Investigation, Writing - Original Draft};
\textbf{Jintu Zhang}: \textit{Software, Methodology};
\textbf{Tingjun Hou}: \textit{Writing - Review \& Editing};
\textbf{Michele Parrinello}: \textit{Conceptualization, Writing - Review \& Editing};
\textbf{Luigi Bonati}: \textit{Conceptualization, Methodology, Investigation, Writing - Original Draft, Supervision}.

\bmsubsection*{Acknowledgments}
We acknowledge ISCRA for awarding this project access to the LEONARDO supercomputer, owned by the EuroHPC Joint Undertaking, hosted by CINECA (Italy).
We acknowledge funding from the Bundesministerium für Forschung, Technologie und Raumfahrt (BMFTR), Hydrogen flagship project: TransHyDE Forschungsverbund AmmoRef, FKZ 03HY203A.
We thank A. Tosello Gardini for useful discussions and G. Rossi and D. Polino for providing feedback on the manuscript.

\bmsubsection*{Conflicts of Interest}
The authors declare no conflicts of interest.

\bmsubsection*{Data Availability Statement}
The multitask MACE implementation is available at \href{https://github.com/luigibonati/mace}{https://github.com/luigibonati/mace}, and the modified LAMMPS code is available at \href{https://github.com/luigibonati/lammps}{https://github.com/luigibonati/lammps}. The input files for the training and the enhanced sampling simulations are available in the GitHub repository \href{https://github.com/luigibonati/charge-cvs-supporting}{https://github.com/luigibonati/charge-cvs-supporting}; the PLUMED inputs are also deposited in the PLUMED-NEST archive.

\bibliography{references}

\clearpage

\setcounter{section}{0}
\renewcommand{\thesection}{S\arabic{section}}

\setcounter{figure}{0}
\renewcommand{\thefigure}{S\arabic{figure}}

\setcounter{equation}{0}
\renewcommand{\theequation}{S\arabic{equation}}

\setcounter{table}{0}
\renewcommand{\thetable}{S\arabic{table}}

\twocolumn[{%
  \begin{center}
    {\Large\bfseries Supporting Information\par}
    \vspace{0.6em}
    {\large\bfseries Charge-Based Collective Variables for Enhanced Sampling
    of Reactive Processes\par}
    \vspace{0.5em}
    Simone Perego, Jintu Zhang, Tingjun Hou,
    Michele Parrinello, and Luigi Bonati\par
  \end{center}
  \vspace{2em}
}]


\section{Machine-learning models}

Three types of machine-learning (ML) models were trained using a modified version of MACE v0.3.15: a standard energy--force model (EF), a single-task charge model (Q), and a multitask energy--force--charge model.

All models used two interaction layers, 256 scalar channels, a correlation order of 3, and a radial cutoff of \(6~\text{\AA}\). Training was performed in single precision using the Adam optimizer, with a weight decay of \(5\times10^{-7}\) and gradient clipping at a norm of 10. Training proceeded in two stages: an initial stage through epoch 800 with a learning rate of \(10^{-2}\), followed by a refinement stage through epoch 1400 with a learning rate of \(10^{-3}\). The relative loss weights for each model and training stage are reported in Table~\ref{tab:mace-training-weights}. Four independently initialized replicas were trained for each model type using different random seeds.

\begin{table}[htbp]
    \centering
    \caption{Relative weights of the energy (\(w_E\)), force (\(w_F\)), and charge (\(w_q\)) loss terms during the two training stages.}
    \label{tab:mace-training-weights}
    \begin{tabular}{lcc}
        \hline
        Model
        & First stage \((w_E,w_F,w_q)\)
        & Second stage \((w_E,w_F,w_q)\) \\
        \hline
        EF  & \((1,100,-)\) & \((1000,100,-)\) \\
        Q   & \((-,-,1)\)   & \((-,-,1)\) \\
        Multitask & \((1,100,1)\) & \((1000,100,50)\) \\
        \hline
    \end{tabular}
\end{table}

\begin{figure*}[t]
\centering
\includegraphics[width=0.85\linewidth]{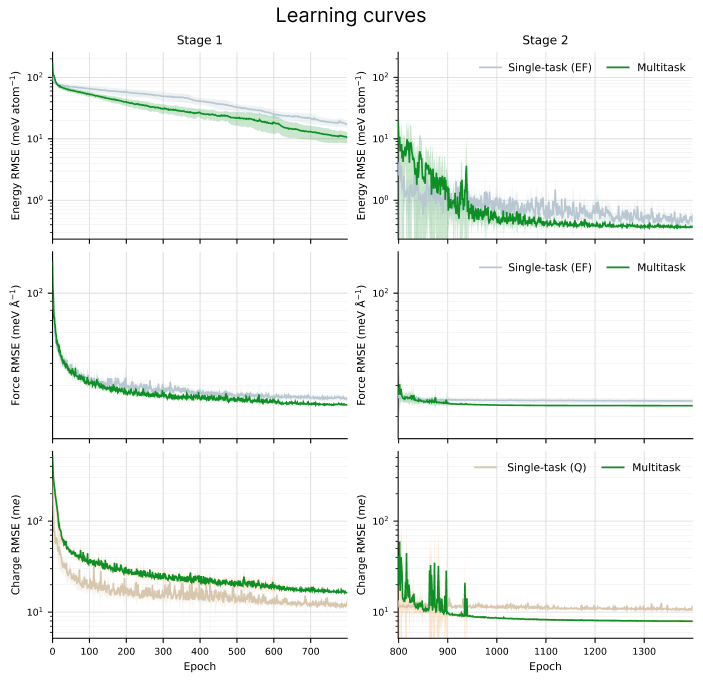}
\caption{\textbf{Learning curves for single-task and multitask models.} Root-mean-square errors (RMSEs) in energy per atom (top), atomic forces (middle), and atomic partial charges (bottom) during the first (left) and second (right) training stages. The multitask model is compared with models trained separately on energies and forces (EF) or charges (Q). Solid lines and shaded bands indicate the mean and standard deviation across four independently initialized models.}
\label{fig:si-curves}
\end{figure*}

\section{Training datasets}

The models were trained on configurations generated in previous studies of \ce{N2} dissociation on Fe(111)~\cite{Bonati2023} and ammonia dehydrogenation on FeCo(110)~\cite{Perego2024DEAL}. The reference datasets contain density-functional theory (DFT) energies and forces calculated at the PBE level using Quantum ESPRESSO, together with atomic partial charges obtained by Bader partitioning of the electron density~\cite{Bader1990,Henkelman2006}. Configurations were collected through \textit{ab initio} simulations and active-learning procedures based on neural networks and Gaussian processes. Further details are provided in the respective publications.

For \ce{N2}/Fe(111), the training and validation sets contained 6,269 and 548 configurations, respectively. These configurations form a subset of the datasets generated in Ref.~\cite{Bonati2023} for which Bader charges were also calculated. The reference valence electron counts were 8 and 5 for Fe and N, respectively. For \ce{NH3}/FeCo(110), the original training and validation splits were retained, comprising 4,762 and 250 configurations, respectively. Here the reference valence counts in the pseudopotentials were 16, 5, and 1 for Fe, N, and H, respectively.

\section{Simulations}

Molecular dynamics simulations were performed using a modified version of LAMMPS~\cite{Thompson2022} that passes the charge-based collective variable (CV) to PLUMED~\cite{Tribello2014} using the \verb|EXTRACV| functionality. A time step of 0.5~fs and periodic boundary conditions parallel to the surface were used. The equations of motion were integrated using the velocity-Verlet algorithm, and the temperature was maintained at 700~K using a canonical stochastic velocity-rescaling thermostat \cite{bussi2007canonical} with a relaxation time of 100~fs.

\textbf{\ce{N2} dissociation on Fe(111).}
The system consisted of a 12-layer slab containing 192 Fe atoms and one \ce{N2} molecule. The bottom three layers were held fixed. Enhanced sampling was performed using \verb|OPES_METAD_EXPLORE| with three sets of CVs: (i) the N--N distance, \(d_{\mathrm{NN}}\); (ii) \(d_{\mathrm{NN}}\) together with a continuous N--Fe coordination number; and (iii) the molecular charge, \(s_q^{\mathrm{sum}}=q_{\mathrm{N}_1}+q_{\mathrm{N}_2}\). The N--Fe coordination number was calculated between the two nitrogen atoms and the Fe atoms using a rational switching function with \(r_0=1.0~\text{\AA}\), \(n=6\), and \(m=12\).
For each of the three CV sets, four independent replicas were run for 4~ns each, giving 12 trajectories and 48~ns of sampling in total. All replicas used an OPES barrier parameter of 1.0~eV and bias updates every 200 steps. To limit excursions of \ce{N2} away from the surface, a reflecting wall was placed 10~\AA{} above the surface. A harmonic upper-wall restraint was also applied for \(d_{\mathrm{NN}}>2~\text{\AA}\).

\textbf{Ammonia dehydrogenation on FeCo(110).}
The system consisted of a five-layer FeCo(110) slab containing 120 metal atoms and one ammonia molecule, with the bottom two metal layers held fixed. 

The biased CV counted the hydrogen atoms with negative predicted charge, i.e. those bonded to nitrogen,
\begin{equation}
    s_q^{\mathrm{count}}=\sum_{i\in \mathrm{H}}\frac{1}{2}\left[1-\tanh\left(\frac{q_i-q_0}{\sigma}\right)\right],
\end{equation}
with $q_0=0$ and $\sigma=0.3\,e$, where the sum runs over the three H atoms of the initial ammonia molecule.
The same three atoms were included throughout the successive dehydrogenation steps, irrespective of their instantaneous bonding. The OPES bias was updated every 200 steps, using a barrier parameter of 1.25~eV. The length of the simulation was 8~ns. 

As before, a reflecting wall acting on the nitrogen atom was placed at 10~\AA{} above the surface. Additional restraints limited the maximum N--H separation and maintained contact between nitrogen and the metal surface. The first acted on the smooth maximum of the three N--H distances, evaluated using \texttt{MAX=\{BETA=0.1\}}. A quadratic upper wall was placed at 2.2~\AA{}, with a force constant of 0.2~eV and a length scale of 0.1~\AA{}. The second restraint was a quadratic lower wall at \(C_{\mathrm{N,FeCo}}=0.6\), with a force constant of 0.2~eV and a scale of 0.1. For this restraint, \(C_{\mathrm{N,FeCo}}\) was evaluated over the mobile metal atoms using a rational switching function with \(d_0=2.0~\text{\AA}\), \(r_0=1.0~\text{\AA}\), \(n=6\), and \(m=12\).

\end{document}